\documentclass{article}
\usepackage{spconf,amsmath,graphicx}
\usepackage{booktabs}
\usepackage[hidelinks]{hyperref}

\title{ANCHORFV: Training-free anchor consistency for face-voice association across languages and gender}
\name{Pratham Gupta$^{1}$, Hemant Yadav$^{2}$, Rajiv Ratn Shah$^{1}$}
\address{$^{1}$Indian Institute of Technology Kanpur, India \qquad $^{2}$A*STAR IAIC, Singapore}

\begin{document}
\ninept
\maketitle

\begin{abstract}
This paper describes AnchorFV, our system for the Face-voice Association across LAnguages and Gender (FLAG) 2027 Challenge, which asks whether a face image and a voice clip belong to the same person when the voice is in a language unseen during training and when impostors share the gender of the true speaker. We train small two-tower networks on top of frozen face and speaker encoders, using a contrastive loss and external identities from VoxCeleb. We add a training-free anchor consistency term, which compares the face and the voice of a trial with averaged embeddings of identities from public corpora. The system reaches an overall equal error rate of 14.42\%, against 35.32\% for the official baseline, and ranked first.
\end{abstract}


\begin{figure*}[t]
\centering
\includegraphics[width=\textwidth]{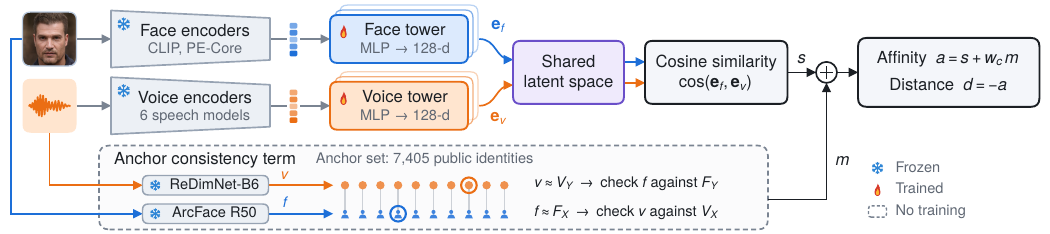}
\caption{Overview of AnchorFV: towers give $\mathbf{e}_f$, $\mathbf{e}_v$ and score $s$, the anchor term gives $m$, and $d = -a$ is submitted, with $w_c$ a fixed weight.}
\label{fig:overview}
\end{figure*}

\section{Introduction}
\label{sec:intro}

Face-voice association is the task of deciding whether a face and a voice belong to the same person. It underlies tasks that must attribute speech to the right face, such as audio-visual speaker diarization~\cite{chung20}, active speaker detection~\cite{loconet,castasd} and cross-modal retrieval~\cite{nagrani18}. It is usually evaluated as cross-modal verification, measured by the equal error rate (EER). The FAME challenges~\cite{fame24,fame26} studied it across languages on the multilingual MAV-Celeb dataset~\cite{mavceleb}.

The Face-voice Association across LAnguages and Gender (FLAG) 2027 Challenge~\cite{flag27} extends this in two ways. Systems are trained on 70 English-speaking identities and tested on 30 unseen ones speaking English (\emph{heard}) or Bengali (Bangla, \emph{unheard}). Impostor faces are drawn freely in the \emph{standard} condition and from the voice's gender in the \emph{gender-constrained} condition. The final score is the mean EER over the four conditions.

Earlier models learn a shared face-voice latent space with a single network~\cite{nawaz19,sbnet}, or with two branches whose embeddings are aligned and fused~\cite{paeff} or kept apart by maximum class separation~\cite{msm}. 
\begin{table}[b]
\caption{EER (\%) on the evaluation set. En/Bn: English/Bengali. V1--V4: successive versions, not controlled ablations (V1--V3: earlier heads; V3: earlier anchor term).}
\label{tab:results}
\centering
\setlength{\tabcolsep}{3.7pt}
\begin{tabular}{@{}lccccc@{}}
\toprule
 & \multicolumn{2}{c}{Standard} & \multicolumn{2}{c}{Gender-constr.} & \\
\cmidrule(lr){2-3}\cmidrule(lr){4-5}
System & En & Bn & En & Bn & Overall \\
\midrule
Baseline (FOP)~\cite{fop} & 29.10 & 32.90 & 39.40 & 39.90 & 35.32 \\
\midrule
V1: Challenge data only & 20.41 & 18.20 & 29.33 & 33.80 & 25.43 \\
V2: + VoxCeleb identities & 20.41 & 14.46 & 27.40 & 27.93 & 22.55 \\
V3: + anchor term & 13.27 & 13.47 & 21.15 & 24.86 & 18.19 \\
V4: AnchorFV (final) & \textbf{8.67} & \textbf{9.48} & \textbf{19.71} & \textbf{19.83} & \textbf{14.42} \\
\bottomrule
\end{tabular}
\end{table}
The strongest FAME 2026 systems relied on pretrained encoders, mapping frozen face and speaker embeddings into a shared space~\cite{simic} or adapting a multimodal foundation model~\cite{farhadipour}; earlier work found same-gender impostors hard to reject~\cite{tao}. Our system, AnchorFV (Fig.~\ref{fig:overview}), makes two choices. First, a light contrastive model on frozen encoders uses thousands of external identities. Second, a training-free \emph{anchor consistency term} adds identity evidence from public corpora: face and voice embeddings cannot be compared directly, but each can be compared with a known person's.\footnote{Code: \url{https://github.com/prathamg007/FLAG2027}}

\section{Method}
\label{sec:method}

\subsection{Data and pretrained encoders}
\label{ssec:data}

The challenge training set~\cite{flag27} contains 6,485 face-voice pairs of 70 identities. As external training data we add 1,211 VoxCeleb1~\cite{vox1} and 6,111 VoxCeleb2~\cite{vox2} identities (VoxCeleb1 faces from~\cite{nagrani18}), for a total of 7,392 identities and 157,277 face images. MAV-Celeb v2~\cite{mavceleb}, an earlier English and Hindi release of the organizers, is used only for validation and anchor construction, not for training.

Faces are encoded with CLIP ViT-L/14~\cite{clip} and PE-Core-L/14-336~\cite{pecore}, and with ArcFace R50~\cite{arcface} for the anchor term only. Voices are encoded with WavLM-base-plus~\cite{wavlm}, the wav2vec2-large-robust age and gender model~\cite{wav2vec2,burkhardt}, and the speaker verification networks ECAPA-TDNN~\cite{ecapa}, ReDimNet-B6, ReDimNet-M~\cite{redimnet} and WeSpeaker ResNet293-LM~\cite{wespeaker}. All encoders are frozen and used as publicly released. No Bengali data was deliberately added or selected for our own training, adaptation, calibration, threshold selection or model selection.

\subsection{Two-tower model and ensemble}
\label{ssec:twotower}

Face and voice encoders output embeddings in unrelated spaces, so small towers first map both into a shared space. In each model, the L2-normalized embeddings of the chosen face (voice) encoders are concatenated into a face (voice) vector. Each vector passes through its own projection tower, Dropout $\rightarrow$ Linear(1024) $\rightarrow$ BatchNorm $\rightarrow$ ReLU $\rightarrow$ Dropout $\rightarrow$ Linear(128) $\rightarrow$ L2 normalization, into a shared 128-d space, where the base score is their cosine similarity.

The towers are trained with a symmetric multi-positive InfoNCE loss~\cite{oord,khosla}. Each batch holds 256 identities with two faces and two voices each, sampled independently; for each voice, the faces of the same identity in the batch are positives and all other faces negatives, and vice versa. The temperature is fixed to 0.02 or 0.03. We train for 2,000 steps with AdamW~\cite{adamw} (learning rate $3\cdot10^{-4}$, weight decay 0.05) and a one-cycle schedule, sampling challenge identities 20 times more often than external ones, optionally followed by 200 steps at $10^{-5}$ on the challenge identities only. Temperature, dropout and last stage are chosen per condition by a fixed validation rule.

The ensemble averages nine base configurations per condition with equal weights, each averaging ten random seeds. They come from three generations with different inputs (CLIP faces; CLIP and PE-Core faces with ResNet293 added on the voice side; CLIP faces with ResNet293 added), each trained on three voice-encoder subsets. The gender-constrained conditions add four \emph{gender-expert} members, each mixing a male-only and a female-only network by the probability that the voice is female, estimated by logistic regression.

\subsection{Anchor consistency term}
\label{ssec:anchor}

The \emph{anchor set} contains one entry, or \emph{anchor}, for each of 7,405 identities of VoxCeleb1, VoxCeleb2 and MAV-Celeb v2. An anchor consists of a face anchor $F_i$, the mean ArcFace R50 embedding of the identity's images, and a voice anchor $V_i$, the mean ReDimNet-B6 embedding of its clips. For a trial with ArcFace embedding $f$ and ReDimNet-B6 embedding $v$, let $X$ be the anchor whose face anchor is closest to $f$ and $Y$ the anchor whose voice anchor is closest to $v$. With $\sigma$ the logistic function,
\begin{equation}
\begin{aligned}
m ={}& \sigma\!\left(\tfrac{\cos(f,F_X)-0.50}{0.05}\right)\bigl(\cos(v,V_X)-0.45\bigr)\\
&+\sigma\!\left(\tfrac{\cos(v,V_Y)-0.65}{0.05}\right)\bigl(\cos(f,F_Y)-0.30\bigr).
\end{aligned}
\label{eq:anchor}
\end{equation}
Each product in Eq.~(\ref{eq:anchor}) is a gate times a check. The first finds the closest face anchor and, once $\cos(f,F_X)$ exceeds about 0.5, checks whether the voice agrees with the paired voice anchor, raising or lowering the score. The second finds the closest voice anchor and, once $\cos(v,V_Y)$ exceeds about 0.65, checks the face against its paired face anchor. If neither modality is close to an anchor, both gates stay closed and $m \approx 0$. The term has no trained parameters and outputs no identity. Its constants were set on DEV2 (Sec.~\ref{sec:exp}), and the gates rarely open for people without an anchor: on the 67 challenge training identities that have none, the face gate opens for 0.00\% of the images and the voice gate for 0.08\% of the clips.

The match affinity of a trial is $a = s + w_c\, m$, where $s$ is the mean score of the ensemble members and $w_c$ is fixed per condition $c$ by one rule on DEV2-short, $w_c = 3\,\mathrm{sd}(s_c)/\mathrm{sd}(s_\mathrm{ref})$, with $s_\mathrm{ref}$ the score of a reference ensemble trained with a learned temperature and sd the standard deviation on DEV2-short, averaged over its four conditions. This keeps the balance of $s$ and $m$ when a sharper temperature narrows $s$, giving $w_c$ of 1.61 and 1.01 (standard; English, Bengali) and 1.50 and 1.24 (gender-constrained). The submitted distance is $d = -a$, up to a positive scale per condition.

\noindent\textbf{Challenge compliance.} No progress- or evaluation-phase data was used for training, model selection, calibration, thresholds, statistics or weights. Trials are scored independently, without clustering or score normalization.

\section{Experiments}
\label{sec:exp}

\noindent\textbf{Validation.} All parameters, weights and thresholds were set on development data: 7-fold cross-validation (CV) by identity over the 70 challenge identities, and DEV2, the MAV-Celeb v2 validation set (83 identities; English and Hindi; four conditions). DEV2-short is DEV2 with voices cut to challenge training clip lengths. For DEV2, the anchor set excludes MAV-Celeb v2, so only the 37 identities also in VoxCeleb have anchors; the towers also train on this overlap.

\noindent\textbf{Results.} Against the official FOP baseline~\cite{fop} (Table~\ref{tab:results}), AnchorFV reduces the overall EER from 35.32\% to 14.42\%, a 59\% relative reduction. With standard impostors, the unheard language is almost as easy as the heard one (9.48\% vs.\ 8.67\%), suggesting that frozen speaker encoders transfer across languages. Same-gender impostors roughly double the error and remain the main open problem.

V1--V3 show where the gains come from: external identities help most in the unheard language, and the anchor term gives the largest step. The rest comes from speaker-verification voice inputs, refined recipes, a larger ensemble and gender experts. In CV, the general image model CLIP was a much better face input than the face recognizer ArcFace (23.47\% vs.\ 34.06\% EER), suggesting broad appearance cues match the voice better than identity features.

On DEV2-short, the average EER is 22.21\% for the two-tower ensemble, 21.83\% with gender experts, 20.13\% for the anchor term alone and 10.44\% for both together, which helps most for identities with an anchor (20.33\% to 5.49\%) but also for those without one (23.02\% to 16.43\%): an impostor face that matches an anchor brings a voice anchor that contradicts the trial voice. These gains exceed those on the evaluation set and do not estimate test performance.

\noindent\textbf{Limitations.} The anchor gain depends on how many test identities are in public corpora, and each test condition has just 392--802 trials.

\section{Conclusion}
\label{sec:conclusion}

In AnchorFV, frozen speaker encoders with a small contrastive model transfer well to an unheard language, and a training-free comparison with public identities adds substantial evidence.

\noindent\textbf{Compliance with ethical standards.} This work uses the FLAG 2027 challenge data, the VoxCeleb1~\cite{vox1}, VoxCeleb2~\cite{vox2} and MAV-Celeb v2~\cite{mavceleb} corpora and the public pretrained checkpoints of Sec.~\ref{ssec:data}; no new human-subject data was collected. The face in Fig.~\ref{fig:overview} is synthetic, from the SFHQ dataset~\cite{sfhq}.

\end{document}